\documentclass[onecolumn]{article}

\usepackage{graphicx}
\usepackage{amsmath}
\usepackage{amssymb}
\usepackage{bigstrut}
\usepackage{tabularx,ragged2e,booktabs,caption,authblk}
\newcolumntype{C}[1]{>{\Centering}m{#1}}

\everymath{\displaystyle}
\usepackage{fullpage}
\usepackage{cite}
\usepackage{float}
\usepackage{url}

\begin{document}

\title{Modeling behaviorally mediated biological control of potentially toxic invasive pests}

\author{Daniel Str\"{o}mbom\thanks{\mbox{Corresponding author: stroembp@lafayette.edu}}, Jacqueline Brochu, Leah Rudolph \\\small{Department of Biology, Lafayette College,  Easton, PA 18042, USA.}}
\date{}
\maketitle
\begin{abstract}

The emergence of predator responses to novel or potentially toxic prey is a challenge in understanding and managing biological invasions. Native predators often fail to exploit an invader upon first contact, and classical predator–prey models provide little insight into how such feeding behaviors originate or spread. Behavioral processes, including individual learning, social transmission, and avoidance of toxic prey, may therefore play an important role in determining whether effective biological control can arise. The spotted lanternfly (\textit{Lycorma delicatula}) provides a recent representative example. Although management efforts in newly invaded regions have relied heavily on non-biological controls, a growing number of native predators have been observed attacking lanternflies, and recent theoretical work shows that social learning in birds can, under certain conditions, produce a collective feeding response capable of suppressing the pest. Predator species, however, differ widely in sociality and sensitivity to prey toxicity, and it remains unclear how these factors interact to shape the likelihood, speed, and extent of control. Here we develop a general behavioral framework encompassing all combinations of predator sociality and toxicity sensitivity. The models describe how predators adopt a novel prey type through spontaneous innovation, direct experience, and social observation, and each admits explicit solutions. We identify conditions under which different predator types may generate collective control, quantify their relative rates of behavioral adoption, and characterize how toxicity and information transmission determine long-term outcomes. Although motivated by the lanternfly system, the framework applies broadly to invasive prey whose consumption must be learned or socially transmitted, and may reduce risks associated with traditional biocontrol programs.

\end{abstract}

\section{Introduction}\label{sec1}

Predicting and managing the spread of invasive species often hinges not only on their intrinsic growth rates and ecological impacts, but also on how native predators respond to novel, and in some cases toxic, prey. Across a wide range of invasions, predators initially fail to recognize or exploit the new species, and classical predator–prey theory offers little insight into how such behaviors emerge or how quickly they might spread. The spotted lanternfly (\textit{Lycorma delicatula}) provides a current example of this general problem. Originally native to China, India, and Vietnam \cite{Jung2017}, it has established invasive populations in South Korea, Japan, and the United States \cite{Dara2015,Nakashita2022,Zhang2023}, where its expansion has been rapid \cite{NYSIPM2024,Cook2021,Strombom2024b} and forecast to continue across multiple continents \cite{Wakie2020, Jung2017,Numgung2020}. Because the lanternfly poses significant economic and ecological risks \cite{Urban2020,Urban2023} and has the potential to invade new regions such as Europe \cite{EPPO}, understanding how native predators might come to recognize, tolerate, and collectively exploit a novel prey is both a system-specific concern and an instance of a broader theoretical question in invasion biology. Such responses are consistent with naïveté theory, which suggests that exotic prey are often initially unrecognized or poorly exploited by native predators, but may be increasingly incorporated into native food webs through experience and exposure \cite{Carlsson2009,Parker2023}.

In 2014 the spotted lanternfly was discovered in Berks County, Pennsylvania, in the United States and it is believed it arrived there in 2012 \cite{Barringer2015}. Since then it has spread to 18 states \cite{NYSIPM2024} despite a range of management efforts. For example, quarantines to contain the infestation \cite{Urban2020}, a variety of insecticides \cite{Leach2019}, traps \cite{Francese2020}, egg scraping \cite{Cooperband2018}, bark injections, and removing the preferred host \cite{Rowe2020, Aphis2018}. However, despite extensive use of such non-biological controls, the growth and spread of the U.S. lanternfly population has continued.

It is believed that a key reason for the invasive lanternfly's success in the U.S. and elsewhere is a lack of natural enemies \cite{Barringer2016}. In its native range, the egg parasitoid \textit{Anastatus orientalis} \cite{Kim2011, Wu2023} and nymph parasitoid \textit {Dryinus browni} \cite{Yan2008} keep the population in check, and studies have been conducted to assess the potential efficacy of similar parasite-based biological controls of the lanternfly in the U.S. In particular, the already present egg parasitoid \textit {Ooencyrtus kuvanae} has been shown to destroy approximately 2\% of eggs \cite{Liu2019a} and the native entomopathogen \textit {Beauveria bassiana} suppress late stage nymphs (48\% reduction) and adult populations (43\% mortality) \cite{Clifton2020}. However, a modeling study that generalized these empirical studies to account for population dynamics showed that even if these two are combined the population will still grow at a rate of $\lambda=1.58$ if all lanternfly are treated with the control, and substantially faster than that if a smaller proportion of the total lanternfly can be treated (See Fig. 3 in \cite{Strombom2021}). Although these agents cannot by themselves provide complete control, they may contribute meaningfully, and it appears increasingly likely that effective suppression of the spotted lanternfly in regions where it is established will require some form of biological control. At the same time, classical biological control based on the deliberate introduction of non-native enemies has a mixed record, with well-documented non-target impacts, context-dependent success, and ecosystem-scale side effects \cite{Davis2009}, motivating complementary strategies that rely more heavily on native predators where possible.

Up until recently only a few U.S. organisms were known to kill lanternfly, e.g. the wheel bug (\textit {Arilus cristatus}) \cite{Barringer2016}, the stink bug (\textit{Apoecilus cynicus}) \cite{Barringer2016}, entomopathogen \textit {Beauveria bassiana} \cite{Clifton2020}, and egg parasitoid \textit{Ooencyrtus kuvanae} \cite{Liu2019a}. However, that list has grown substantially to include egg parasitoid \textit{Anastatus reduvii} \cite{West2025}, Carolina mantid (\textit {Stagmomantis carolina}) \cite{Johnson2023}, the black carpenter ant (\textit{Camponotus pennsylvanicus}) and others \cite{Johnson2023,Johnson2025}. These observations indicate that native predators may already be engaging with the lanternfly and raise the possibility that behavioral processes such as learning and social transmission could play an important role in the emergence of biological control. Such emerging predation is consistent with broader findings that native predators can rapidly learn or habituate to alien prey, often incorporating them into their diets over ecological timescales and, in some cases, exerting strong biotic resistance to invasion \cite{Carlsson2011,Robbins2013,Parker2023}.

Models of biological control are widespread and often based on Lotka–Volterra–type predator–prey systems \cite{Murdoch1985,Hastings1997,Rafikov2008,Jiao2016,Colombo2020,Ayoade2024}. These models describe interactions between prey and predators at the population level and typically assume that the prey form a primary food source, that all prey are equally consumable, and that population changes occur over timescales long enough for these assumptions to hold. However, for invasive pests and potential native predators, such assumptions may not apply. Interactions are often rare, predators may have alternative food sources, and unfamiliar prey may be toxic or only occasionally encountered \cite{Barringer2016,Song2018,Johnson2023}. In these cases, the process by which predators come to recognize, test, and learn to consume a novel prey may be as important as the subsequent population dynamics.

\cite{Strombom2024} introduced a behavioral framework for biological control based on this idea, showing that social information transmission can generate rapid collective responses to a novel, potentially toxic prey. That model focused on a single behavioral pathway, namely social predators sensitive to toxicity, and thus represented only one part of the much broader diversity of predator strategies observed in nature. Recent observations reveal lanternfly predators that differ not only in social structure but also in tolerance to prey toxicity \cite{Johnson2023,Johnson2025}, suggesting that multiple behavioral mechanisms may interact to determine whether and how a new prey type is adopted. This raises a general theoretical question of how do sociality, toxicity sensitivity, and spontaneous innovation combine to shape the emergence, stability, and strength of predator responses to novel prey?

Here we provide the first unified analytical framework covering all combinations of predator sociality and toxicity sensitivity, with explicit solutions in each case. Although motivated by the spotted lanternfly system, the framework applies broadly to invasive prey whose consumption must be learned and socially transmitted rather than assumed. By placing these behavioral mechanisms within a common mathematical structure, the model identifies the conditions under which collective biological control can emerge and persist, and clarifies how different predator types contribute to the process. This perspective adds to classical predator-prey theory by focusing on the behavioral routes through which predators become control agents, offering a general approach relevant to a wide range of biological invasions.

\section{Models}\label{sec2}
We begin by summarizing the model in \cite{Strombom2024} and then explain how we modify and extend it here. They consider a population of predatory social birds that may feed on a spotted lanternfly-like prey. At each time $t$, a bird may, or may not, be a lanternfly eater depending on its previous experiences of either eating a lanternfly itself or observing flock mates eat them. The proportion of birds that are lanternfly eaters at time $t$ is denoted by $p=p(t)$ (so a proportion $1-p$ of the birds are not lanternfly eaters). In addition, some lanternfly may have fed on a toxicity-inducing host plant, and the proportion that have and are toxic is denoted by $q$ (so a proportion $1-q$ of the prey population are not toxic). See Fig. 1A in \cite{Strombom2024}. Birds and lanternfly interact at a rate of $r_i$ (interactions per time step) and each interaction is observed by another bird with probability $r_o$, so the observed interaction rate between birds and lanternfly is $r_i r_o p$. An observed interaction will be positive with probability $1-q$ and negative with probability $q$, so the rate of becoming a lanternfly eater (after observing a positive interaction) is $r_i r_o p(1-q)$. Finally, the proportion available to become lanternfly eaters is $1-p$, so the transition rate from non-eaters to eaters is $r_i r_o p(1-q)(1-p)$. The transition rate from eater to non-eater can occur in two ways: either by observing a negative reaction, which happens at a rate $r_i r_o p q$, or by experiencing toxicity directly by eating a toxic lanternfly, which occurs at rate $r_i q$. The total transition rate from eater to non-eater is therefore $(r_i r_o p q + r_i q)p$. Thus, the rate of change in the proportion of lanternfly eaters is

\begin{equation} \frac{dp}{dt} = r_ir_op(1-q)(1-p) - (r_ir_opq+r_iq)p = r_ip(r_o(1-q-p)-q)\label{eq:1}. \end{equation} 

To capture the full range of predator types now observed, we generalize and extend this framework so that the social learning component and the toxicity sensitivity component can vary independently. All possible combinations of these characteristics are  \\

\noindent Model I: Social and sensitive to toxicity,  \\
Model II: Social and not sensitive to toxicity,  \\
Model III: Asocial and sensitive to toxicity, and  \\
Model IV: Asocial and not sensitive to toxicity.  \\

To derive the equations for each case we adjust the rates of transition from non-eater to eater in the conceptual model of \cite{Strombom2024} to reflect the new behavioral assumptions. We use the same symbols as in \cite{Strombom2024} but interpret them differently across cases. We also add a new parameter $\pi$ representing the propensity of non-eaters to spontaneously try to eat a lanternfly, with spontaneous trying occurring at rate $r_i\pi$. In \cite{Strombom2024} the process was initiated by a positive initial proportions of eaters, but here we include this spontaneous-try rate $\pi>0$ so that adoption can begin from $p(0)=0$, provided $q<1$ for toxicity-sensitive predators. Below are the four model forms, and we assume that $r_i>0$ throughout, since otherwise there are no interactions and all models collapse to $dp/dt=0$. \\

\subsection{Model I: Social predators sensitive to toxicity}
\begin{figure}[htbp] 
   \centering
   \includegraphics[width=\columnwidth]{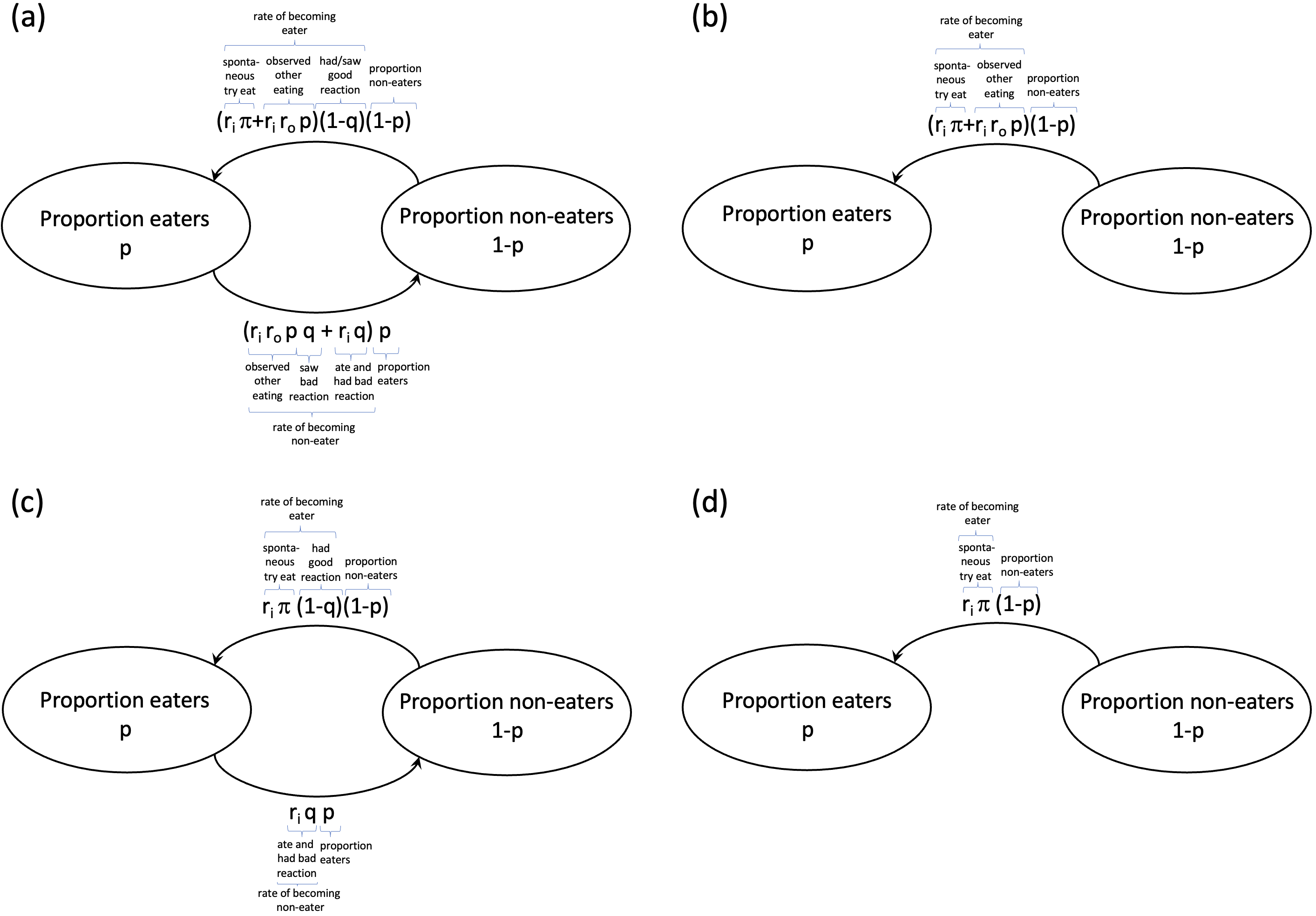} 
   \caption{Description of the models. (a-d) Compartmental representations of the four versions of the generalized collective biological control model. Each diagram shows the proportions of lanternfly eaters and non-eaters, and the directional flows between them determined by the relevant learning and experience processes. (a) Social and sensitive to toxicity. (b) Social and not sensitive to toxicity. (c) Asocial and sensitive to toxicity. (d) Asocial and not sensitive to toxicity.}
   \label{fig:1}
\end{figure}

This is the model from \cite{Strombom2024} with spontaneous try rate $\pi$ added. See Fig. \ref{fig:1}a. The equation in this case becomes \begin{equation} \frac{dp}{dt} = (r_i\pi+r_ir_op)(1-q)(1-p) - (r_ir_opq+r_iq)p = r_i(\pi(1-q) + ((1-q)(r_o-\pi)-q)p - r_o p^2). \label{eq:2}\end{equation}

\subsection{Model II: Social predators not sensitive to toxicity}
Predators can learn from one another by observation, but toxicity does not influence the rate of becoming an eater and there is no mechanism for reverting from eater to non-eater. See Fig. \ref{fig:1}b. The equation in this case becomes \begin{equation} \frac{dp}{dt} = (r_i\pi+r_ir_op)(1-p)=r_i(\pi + (r_o-\pi)p - r_op^2)\label{eq:3}\end{equation}

\subsection{Model III: Asocial predators sensitive to toxicity}
Predators do not learn by observing others, but toxicity ($q$) influences both the rate of becoming an eater and the possibility of reverting to non-eater. See Fig. \ref{fig:1}c. The equation in this case becomes \begin{equation} \frac{dp}{dt} =  r_i\pi(1-p)(1-q)-r_iqp=r_i(\pi(1-q) - (\pi(1-q)+q)p). \label{eq:4}\end{equation}

\subsection{Model IV: Asocial predators not sensitive to toxicity}
Predators neither learn socially nor respond to toxicity, so $q$ has no influence and there is no mechanism for reverting from eater to non-eater. See Fig. \ref{fig:1}d. The equation in this case becomes \begin{equation} \frac{dp}{dt} = r_i\pi(1-p)\label{eq:5} \end{equation}

\section{Results}\label{sec3}
We find that robust biological controls can emerge in each of the four models I–IV, and we present the equilibria, stability, and explicit solutions for each model below. The detailed derivations are provided in the Methods and Calculations section.\\

\subsection{Model I: Social predators sensitive to toxicity}
Define $\alpha = (1-q)(r_o-\pi)-q$ and $\Delta=\sqrt{\alpha^2+4r_o(1-q)\pi}$. Under the assumptions $\pi>0$ and $r_o>0$, the model Equation (\ref{eq:2}) has two distinct equilibria  \begin{equation}p_1^*=\frac{\alpha+\Delta}{2r_o}, \mbox{ always stable} \label{eq:6}\end{equation}
\begin{equation} p_2^*=\frac{\alpha-\Delta}{2r_o}, \mbox{ always unstable}\label{eq:7}\end{equation}

and the explicit solution is this case is 
\begin{equation} p(t)=\frac{p_1^*-p_2^*Ke^{r_ir_o(p_2^*-p_1^*)t}}{1-Ke^{r_ir_o(p_2^*-p_1^*)t}},\label{eq:8}\end{equation} with $K = \frac{p_1^*-p_0}{p_2^*-p_0}$.\\

\subsection{Model II: Social predators not sensitive to toxicity}
Under the assumptions $\pi>0$ and $r_o>0$ the model Equation (\ref{eq:3}) has two equilibria 
\begin{equation}p_1^*=1, \mbox{ always stable.} \label{eq:10}\end{equation}
\begin{equation} p_2^*=-\pi/r_o, \mbox{ always unstable.}\label{eq:11}\end{equation}
and the explicit solution 
\begin{equation} p(t)=\frac{p_1^* -p_2^*Ke^{-r_i(r_o+\pi)t}}{1 - Ke^{-r_i(r_o+\pi)t}}, \label{eq:12}\end{equation}
with $K = \frac{p_1^*-p_0}{p_2^*-p_0}=\frac{p_0-1}{p_0+\frac{\pi}{r_o}}$.\\

\subsection{Model III: Asocial predators sensitive to toxicity}
The model Equation (\ref{eq:4}) has one equilibrium 
\begin{equation}p^* = \frac{\pi(1-q)}{\pi(1-q)+q}, \mbox{ always stable.} \label{eq:13}\end{equation}

and the explicit solution 
\begin{equation} p(t)=p^* + \left(p_0-p^*\right)e^{-r_i(\pi(1-q)+q)t}.\label{eq:14}\end{equation}

\subsection{Model IV: Asocial predators not sensitive to toxicity}
The model Equation (\ref{eq:5}) has one equilibrium 
\begin{equation}p^*=1, \mbox{ always stable} \label{eq:15}\end{equation} and the explicit solution 
\begin{equation} p(t)=1-(1-p_0)e^{-r_i\pi t}.\label{eq:16}\end{equation}

\begin{figure}[h] 
   \centering
   \includegraphics[width=\columnwidth]{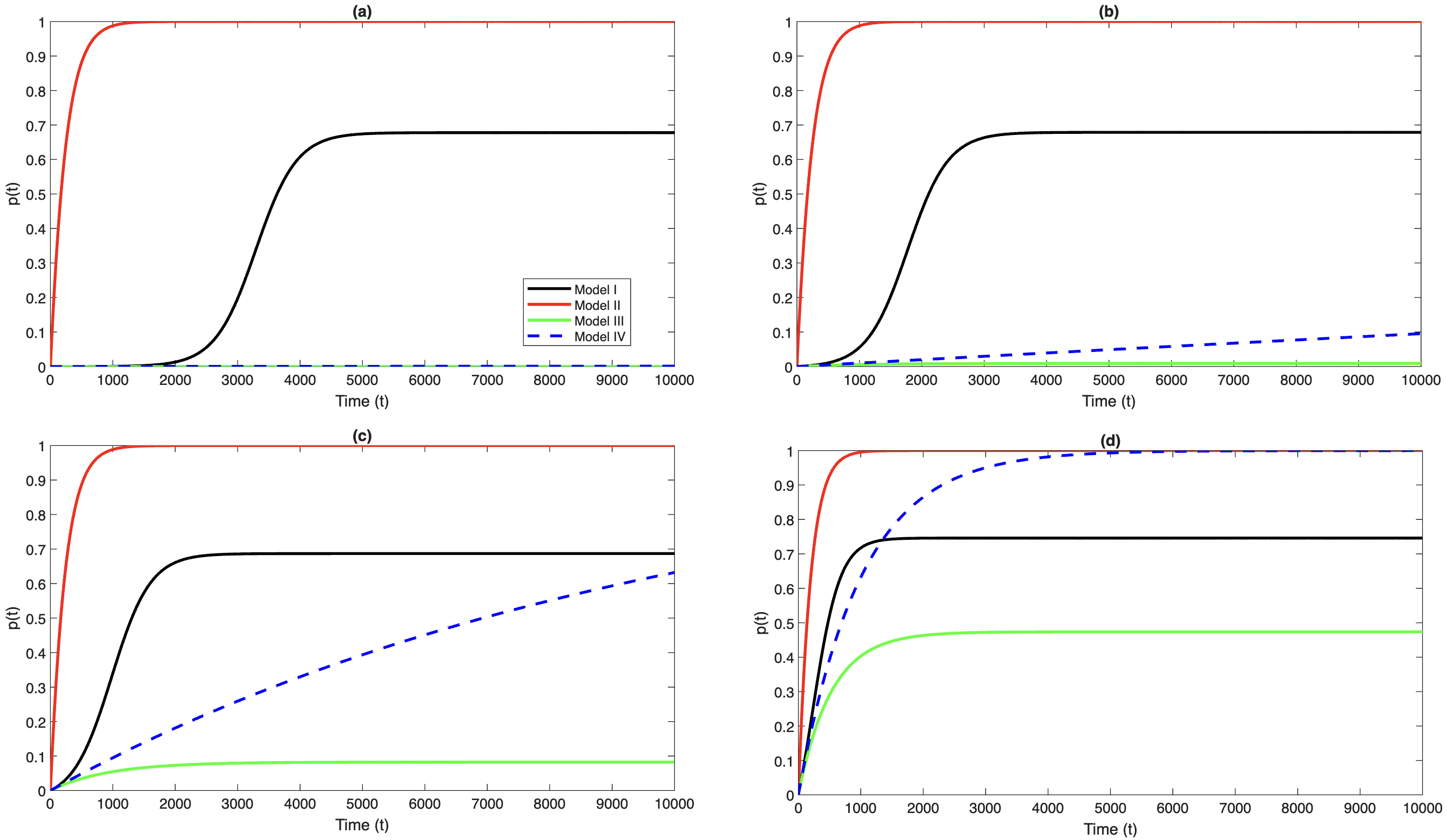} 
   \caption{Influence of the spontaneous-try rate $\pi$ on the temporal emergence of biological control for Models I-IV.  Each panel varies $\pi$ while all other parameters are fixed at $r_i = 0.01$, $r_o = 0.45$, $q = 0.1$, and initial condition $p_0 = 0$.  The values of $r_i$ and $r_o$ were chosen to match those used in \cite{Strombom2024}.  Social predator models (I: black, II: red) show faster emergence of control than asocial predators (III: green, IV: blue).  (a) $\pi=10^{-6}$, (b) $\pi=10^{-4}$, (c) $\pi=0.01$, (d) $\pi=0.1$.}

   \label{fig:2}
\end{figure}

For small spontaneous‐try rates $\pi$, biological control emerges much faster in the models that include sociality than in those that do not (Fig. \ref{fig:2}). Only when $\pi \ge 0.1$ do the asocial models approach the social ones in speed (Fig. \ref{fig:2}d). 

\begin{figure}[h] 
   \centering
   \includegraphics[width=\columnwidth]{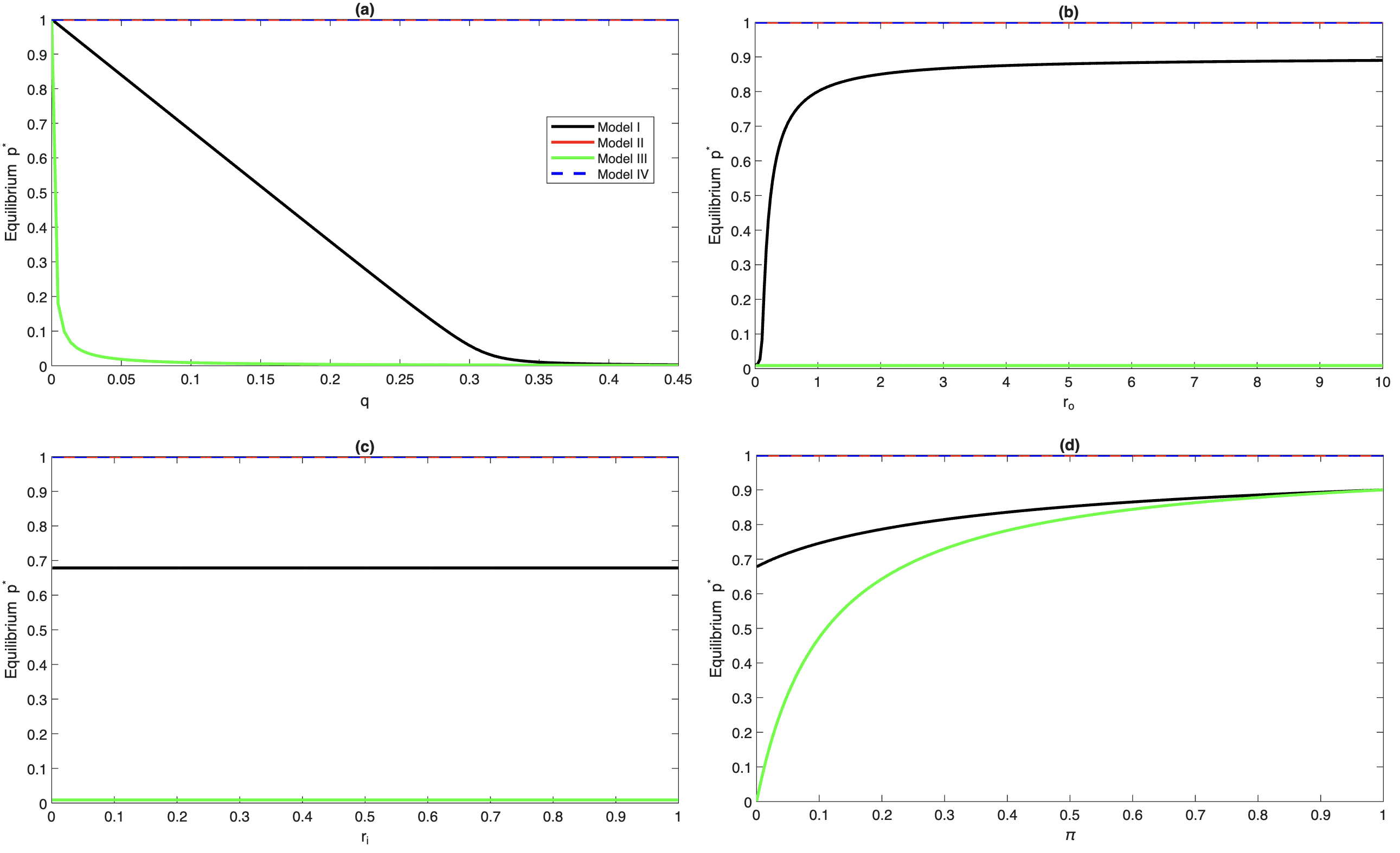} 
   \caption{Stable equilibrium $p^*$ for Models I-IV as each of the four main parameters is varied individually.  In each panel, the parameter shown on the horizontal axis is varied while the remaining three are held fixed at $q = 0.1$, $r_o = 0.45$, $\pi = 0.001$, and $r_i = 0.01$.  The values of $r_i$ and $r_o$ follow those used in \cite{Strombom2024}. (a) Varying $q$.  (b) Varying $r_o$.  (c) Varying $r_i$.  (d) Varying $\pi$.  Sensitivity to toxicity ($q>0$) alters the equilibrium only in Models I and III, while sociality affects equilibrium levels only in Model I.}
   \label{fig:3}
\end{figure}

The equilibrium proportion of predators contributing to control varies with model parameters only when toxicity sensitivity is included ($q>0$). These equilibria depend on $q$ (Fig. \ref{fig:3}a), $r_o$ (Fig. \ref{fig:3}b), and $\pi$ (Fig. \ref{fig:3}d), but not on the interaction rate $r_i$ (Fig. \ref{fig:3}c), which affects only the rate of approach to equilibrium. Figure \ref{fig:3}a shows that model III produces robust control only when $q$ is very small, whereas model I yields a control strength that declines approximately linearly with $q$ up to about $q \approx 0.33$, beyond which it becomes negligible. Figure \ref{fig:3}b demonstrates that only model I is sensitive to the observation rate $r_o$, and that this dependence is highly non-linear.

Together, these results show that sociality accelerates the emergence of biological control and that sensitivity to toxicity constrains its equilibrium extent.

\section{Methods and Calculations}\label{sec4}

We analyze the four models using standard qualitative methods for autonomous ordinary differential equations \cite{Otto}. For an equation of the form
\[
\frac{dp}{dt}=f(p),
\]
equilibria are obtained by solving $f(p^*)=0$, and local stability is determined from the sign of $f'(p^*)$. Specifically, an equilibrium is locally asymptotically stable whenever $f'(p^*)<0$. Explicit solutions are then obtained by separation of variables. The four models considered here fall into two mathematical classes. Models I and II are Riccati equations with constant coefficients, whereas Models III and IV are linear first-order equations. We therefore derive the general solution once for each class and then specialize to the four biological cases by substitution of coefficients.

\subsection{Riccati class: Models I and II}

Consider the general quadratic autonomous equation
\[
\frac{dp}{dt}=a+bp+cp^2,
\]
where $a$, $b$, and $c$ are constants, with $c\neq 0$. Equilibria are the roots of
\[
a+bp+cp^2=0.
\]
When the discriminant $b^2-4ac>0$, as in Models I and II under our assumptions, these are
\[
p_1^*=\frac{-b-\sqrt{b^2-4ac}}{2c}, \qquad
p_2^*=\frac{-b+\sqrt{b^2-4ac}}{2c}.
\]
Equivalently, the differential equation may be written in factored form as
\[
\frac{dp}{dt}=c(p-p_1^*)(p-p_2^*).
\]
Assuming $p_1^*\neq p_2^*$, separation of variables gives
\[
\int \frac{dp}{(p-p_1^*)(p-p_2^*)}
=
\int c\,dt.
\]
Using partial fractions,
\[
\frac{1}{(p-p_1^*)(p-p_2^*)}
=
\frac{1}{p_1^*-p_2^*}\left(\frac{1}{p-p_1^*}-\frac{1}{p-p_2^*}\right),
\]
so integration yields
\[
\frac{1}{p_1^*-p_2^*}
\ln\left|\frac{p-p_1^*}{p-p_2^*}\right|
=ct+C.
\]
Exponentiating and solving for $p(t)$ gives
\[
p(t)=\frac{p_1^*-p_2^*Ke^{c(p_1^*-p_2^*)t}}{1-Ke^{c(p_1^*-p_2^*)t}},
\]
where
\[
K=\frac{p_0-p_1^*}{p_0-p_2^*},
\]
and $p_0=p(0)$. This is equivalent to the form used in Section 3.\\

Local stability follows from
\[
f'(p)=b+2cp.
\]
Evaluating at an equilibrium $p^*$, or equivalently using the factorization $f(p)=c(p-p_1^*)(p-p_2^*)$, determines whether that equilibrium is stable or unstable.

In the repeated-root case $p_1^*=p_2^*=p^*$, the equation reduces to
\[
\frac{dp}{dt}=c(p-p^*)^2,
\]
and separation gives
\[
-\frac{1}{p-p^*}=ct+C,
\]
hence
\[
p(t)=p^*+\frac{p_0-p^*}{1-c(p_0-p^*)t}.\\
\]
We now apply this general result to Models I and II.\\

For \textbf{Model I},
\[
\frac{dp}{dt}
=
r_i\Big(\pi(1-q)+((1-q)(r_o-\pi)-q)p-r_op^2\Big),
\]
so
\[
a=r_i\pi(1-q), \qquad
b=r_i\big((1-q)(r_o-\pi)-q\big), \qquad
c=-r_ir_o.
\]
Thus the equilibria are precisely those given in Section 3,
\[
p_1^*=\frac{\alpha+\Delta}{2r_o}, \qquad
p_2^*=\frac{\alpha-\Delta}{2r_o},
\]
where
\[
\alpha=(1-q)(r_o-\pi)-q, \qquad
\Delta=\sqrt{\alpha^2+4r_o(1-q)\pi}.
\]
Since $c=-r_ir_o<0$, the equilibrium $p_1^*$ is stable and $p_2^*$ is unstable. Substituting these equilibria into the general Riccati solution yields Equation (\ref{eq:8}). Note that because $\pi>0$ the two equilibria never coincide so we do not need to consider that special case here.\\

For \textbf{Model II},
\[
\frac{dp}{dt}=r_i\big(\pi+(r_o-\pi)p-r_op^2\big),
\]
so
\[
a=r_i\pi, \qquad
b=r_i(r_o-\pi), \qquad
c=-r_ir_o.
\]
The equilibria are
\[
p_1^*=1, \qquad p_2^*=-\frac{\pi}{r_o},
\]
with $p_1^*=1$ stable and $p_2^*=-\pi/r_o$ unstable. Substitution into the general Riccati solution gives Equation (\ref{eq:12}).

\subsection{Linear class: Models III and IV}

Consider the general linear equation
\[
\frac{dp}{dt}=A-Bp,
\]
where $A$ and $B$ are constants with $B>0$. The unique equilibrium is
\[
p^*=\frac{A}{B}.
\]
Since
\[
f'(p)=-B<0,
\]
this equilibrium is always locally asymptotically stable. Solving by separation of variables,
\[
\frac{dp}{A-Bp}=dt,
\]
gives
\[
-\frac{1}{B}\ln|A-Bp|=t+C,
\]
and therefore
\[
p(t)=p^*+(p_0-p^*)e^{-Bt}.\\
\]

We now specialize this expression to Models III and IV.\\

For \textbf{Model III},
\[
\frac{dp}{dt}
=
r_i\big(\pi(1-q)-(\pi(1-q)+q)p\big),
\]
so
\[
A=r_i\pi(1-q), \qquad
B=r_i\big(\pi(1-q)+q\big).
\]
Hence
\[
p^*=\frac{\pi(1-q)}{\pi(1-q)+q},
\]
which is always stable, and substitution into the general linear solution gives Equation (\ref{eq:14}).\\

For \textbf{Model IV},
\[
\frac{dp}{dt}=r_i\pi(1-p)=r_i\pi-r_i\pi p,
\]
so
\[
A=r_i\pi, \qquad B=r_i\pi.
\]
Hence
\[
p^*=1,
\]
which is always stable, and the corresponding explicit solution is Equation (\ref{eq:16}).

\section{Discussion}\label{sec12}
Here we have introduced a generalized framework for collective biological control that encompasses all possible combinations of predator sociality and sensitivity to prey toxicity. By extending the social-bird model of \cite{Strombom2024} to include asocial predators and those insensitive to toxicity, and by introducing a spontaneous-try rate $\pi$, we have removed the need for positive initial conditions on proportion eaters while maintaining a mechanistic link to the learning processes underlying the emergence of control. This addition provides a biologically plausible representation of spontaneous innovation, rare exploratory acts that can initiate social learning in natural populations, such as those described in \cite{Fisher1949,Hinde1972,Aplin2015}. Although we have interpreted these results in the context of the spotted lanternfly, the behavioral mechanisms captured by the model are not system-specific and apply broadly to invasive prey whose consumption must be learned, socially transmitted, or influenced by toxicity. This learning-based route to biotic resistance aligns with empirical evidence showing that native predators often increase their exploitation of alien prey with experience, familiarity, or repeated exposure \cite{Carlsson2009,Robbins2013,Carlsson2011}.

Our results show that robust control can, in principle, emerge under any of the four behavioral combinations, but social predators consistently outperform asocial ones, particularly when spontaneous-try rates are low. In such cases, the amplification of rare positive encounters through observation enables social groups to discover and adopt new behaviors far more rapidly than isolated individuals \cite{Sumpter2010,Ward2016,Aplin2015,Campbell1999}. This finding reinforces the conclusions of \cite{Strombom2024} that collective learning can drive biological control, while demonstrating that this effect persists even when the underlying assumptions about toxicity and interaction structure are relaxed. The results also align with recent empirical observations indicating that several social or gregarious species are already preying upon lanternflies in invaded regions \cite{Johnson2023,Johnson2025}. Species such as the black-capped chickadee (\textit{Poecile atricapillus}) and tufted titmouse (\textit{Baeolophus bicolor}), which rely heavily on social learning, may therefore represent promising agents of emergent collective biological control.

Among the four behavioral types, predators that are both social and insensitive to toxicity (Model II) show the most rapid and complete adoption. Once successful interactions occurs, information spreads quickly until all individuals become eaters. Ants (\textit{Camponotus pennsylvanicus}) and yellowjackets (\textit{Vespula} spp.), for instance, combine sociality with tolerance to potential toxins and may therefore sustain highly effective collective predation. Social but toxicity-sensitive predators (Model I) also achieve control, though the equilibrium proportion declines with increasing toxicity, mirroring the behavior predicted in the original bird model \cite{Strombom2024}. 

In contrast, asocial predators rely exclusively on individual experience. Those that are sensitive to toxicity (Model III) achieve high equilibrium adoption only when $\pi(1-q)$ is large relative to $q$. Asocial predators that are insensitive to toxicity (Model IV) can reach complete adoption once initiated, but because they lack social reinforcement, initiation depends entirely on chance encounters. This may explain why documented cases of lanternfly predation are often associated with social species \cite{Johnson2025}. Recent studies have assessed the host specificity of the egg parasitoid \textit{Anastatus orientalis} \cite{Gomez2023} and its parasitism and host-feeding behavior \cite{Marco2024}, providing information relevant to its suitability as a biological control agent.

Beyond its biological implications, the modeling framework developed here is mathematically significant in its own right. Each of the four behavioral-control models reduces to Riccati equations with constant coefficients or first order linear equations, yielding explicit analytical solutions for the transient dynamics and equilibrium behavior. The model in \cite{Strombom2024} is a logistic equation, a special case of the Riccati equation $dp/dt=a+bp+cp^2$ with $a=0$. Adding the spontaneous-try rate introduces the constant term $r_i\pi(1-q)$ in Model I and $r_i\pi$ in Model II, the quadratic term is already present in the original social model. When predators are asocial ($r_o=0$), the quadratic term vanishes and the equations are first-order linear. Together, these models provide a family of constant-coefficient Riccati equations and their linear special cases. Their structure allows stability and sensitivity to be characterized exactly, reveals threshold-like transitions governed by toxicity and spontaneous innovation, and provides a unified mathematical interpretation of the qualitatively distinct behaviors expressed by social, asocial, toxicity-sensitive, and toxicity-insensitive predators. The Riccati form also allows natural extensions, such as time-dependent toxicity functions $q(t)$ or heterogeneous learning rates, while retaining analytical tractability for some functional forms.

These behavioral and mathematical results provide a complementary perspective on classical biological-control theory. Lotka-Volterra-type models, for example \cite{Rafikov2008,Jiao2016,Colombo2020,Ayoade2024}, tend to assume continuous predator-prey interactions and do not represent how predators come to recognize or adopt novel prey types. By modeling control as a process driven by information spread and behavioral adoption, the present framework captures mechanisms that classical population-level models cannot resolve, including the thresholds and feedbacks that govern how quickly native predators can collectively respond to a novel or potentially toxic prey. This behavioral perspective complements demographic models and may help explain variation in control outcomes across invasions where predator familiarity with the invader differs or must be learned.

These advantages are particularly relevant in light of long-standing concerns about traditional biocontrol interventions in invasion biology. As summarized by \cite{Davis2009}, many classical programs based on introducing specialist enemies have suffered from non-target effects, indirect food-web consequences, and difficulties in quantifying benefits beyond declines in the focal pest. High-impact mechanical and chemical control strategies can similarly act as major disturbances that facilitate reinvasion or harm native species. Because our framework is built around predators already embedded in the invaded community, it offers a conceptually different route to biological control, namely one that uses existing trophic relationships, does not require introducing new enemies, and can be linked directly to measurable changes in predator behavior and pest suppression. In this sense, behavioral control by native predators complements, and in some systems may provide a lower-risk alternative to, traditional agent-introduction and eradication-based approaches.

From a management standpoint, these findings complement recent efforts to optimize resource allocation among control strategies \cite{Strombom2025}. Behavioral models such as the one developed here can help identify where investment in biological control is likely to yield the greatest return, particularly by focusing on social predator species capable of maintaining and propagating learned feeding behavior. Integrating this behavioral perspective with quantitative management frameworks may help design multi-scale control strategies that combine traditional interventions (e.g., insecticides, traps, or host removal \cite{Urban2023}) with facilitation of native predator learning and persistence.

In combination, these results suggest that the emergence of biological control through behavioral processes may be far more widespread than is often appreciated. By identifying the conditions under which different predator types can contribute to control, the framework developed here offers a general theoretical basis for understanding predator responses to novel prey and highlights sociality as a key driver in the early stages of invasion. Integrating behavioral dynamics with empirical observations and applied management strategies may therefore provide new opportunities for mitigating the impacts of invasive pests, including, but not limited to, the spotted lanternfly.

\end{document}